\documentclass[amsmath,amssymb,reprint,aip,jcp,twocolumn,10pt,floatfix,fleqn]{revtex4-2}

\usepackage{graphicx}
\usepackage{dcolumn}
\usepackage{amsmath}
\usepackage{amsfonts}
\usepackage{amssymb}
\usepackage{amsbsy}
\usepackage{bm}
\usepackage{mathrsfs}
\usepackage{upgreek}
\usepackage{appendix}
\usepackage{booktabs}
\usepackage{color}

\usepackage[utf8]{inputenc}
\usepackage[T1]{fontenc}
\usepackage{mathptmx}
\usepackage{etoolbox}

\usepackage{physics}

\makeatletter
\def\@email#1#2{%
 \endgroup
 \patchcmd{\titleblock@produce}
  {\frontmatter@RRAPformat}
  {\frontmatter@RRAPformat{\produce@RRAP{*#1\href{mailto:#2}{#2}}}\frontmatter@RRAPformat}
  {}{}
}%
\makeatother
\begin{document}


\title
[Scale-bridging simulations of multistranded perylene bisimide J-aggregates]
{Scale-bridging simulations reveal role of collective motions in
exciton diffusion in multistranded perylene bisimide J-aggregates}
\author{{Bartosz B{\l}asiak}}
\thanks{Authors to whom correspondence should be addressed.}
\affiliation{Institute of Physical and Theoretical Chemistry, Goethe University Frankfurt, Max-von-Laue-Str.\ 7, 60438 Frankfurt, Germany}
\email{blasiak.bartosz@gmail.com}

\author{Leyla P. Razgatlioglu}
\affiliation{Institute of Physical and Theoretical Chemistry, Goethe University Frankfurt, Max-von-Laue-Str.\ 7, 60438 Frankfurt, Germany}

\author{Leandro De Andrade Rohn}
\affiliation{Institute of Physical and Theoretical Chemistry, Goethe University Frankfurt, Max-von-Laue-Str.\ 7, 60438 Frankfurt, Germany}

\author{Frank W{\"u}rthner}
\affiliation{Institut f{\"u}r Organische Chemie und Center for Nanosystems
Chemistry (CNC), Universit{\"a}t W{\"u}rzburg, Am Hubland, 97074 W{\"u}rzburg, Germany}

%
\author{{\newline Irene Burghardt}\thanks{Corresponding author}}
\thanks{Authors to whom correspondence should be addressed.}
\affiliation{Institute of Physical and Theoretical Chemistry, Goethe University Frankfurt, Max-von-Laue-Str.\ 7, 60438 Frankfurt, Germany}
\email{burghardt@chemie.uni-frankfurt.de}

\date{\today}

\begin{abstract}
Exciton diffusion in multistranded perylene bisimide (PBI) supramolecular
assemblies is investigated using a scale-bridging simulation approach, in
order to predict the time scale and mechanism of the emergent, photoinduced
diffusive process from first principles. Based on a novel construction scheme
for vibronic coupling Hamiltonians in extended aggregates, vibronic effects
induced by collective, highly delocalized vibrational modes are treated on par
with local vibrations. Both types of modes are included in high-dimensional
quantum-dynamical simulations of multi-layer Multi-Configuration
Time-Dependent Hartree ({ML-MCTDH}) type, in conjunction with
finite-temperature simulations based on the thermofield dynamics approach. As
a result, vibronic effects over large spatial scales and their impact on
exciton motion are observed in real time. For a three-stranded helical PBI
J-aggregate, a transient expansion of the exciton across the three interacting
strands is seen to give way to quasi-one dimensional diffusion along the
central helix. Concomitantly, the helical aggregate undergoes localized
strain, i.e., a contraction and twist at the location of the exciton, as a
result of the concerted vibronic dynamics of multiple collective modes which
drive the emergent diffusive dynamics. The computed diffusion coefficients,
around 2.8 nm$^{2}$/ps at 300 K, are in good agreement with previous
experimental estimates for related multi-stranded PBI aggregates. Computed
vibronic absorption and emission spectra further validate the procedure.
\end{abstract}

\maketitle


\section*{Introduction}
\label{sec:intro}

Molecular excitons play a crucial role in novel optoelectronic devices and
organic photovoltaics.\cite{KB2015,Barford2013} They represent partially
delocalized molecular excitations which act as light-harvesting
quasi-particles and channel excitonic energy, e.g., towards donor-acceptor
interfaces. Hence, molecular design strategies are called for in order to
promote and control exciton energetics and transport. Recent work has shown
that highly efficient exciton transport can be achieved in ordered
supramolecular assemblies.\cite{Rehhagen2020,Wittmann2020,Sneyd2021} In this
context, self-aggregated dyes like perylene bisimides (PBI) provide an ideal
platform for the targeted optimization of excitonic properties and
transport.\cite{Hecht2020,Herbst2018}

While exciton transport -- or excitation energy transfer (EET) -- has
traditionally been treated by rate theories and kinetic models
\cite{Tamai15,Mikhnenko15,KB2015,MK}, ultrafast time-resolved spectroscopic
studies and novel time-resolved imaging techniques \cite{Huang2017,Huang2019}
have highlighted the quantum coherent character of the elementary EET
events.\cite{Scholes09,Brixner2020} In parallel, refined theoretical modeling,
based on quantum master equations \cite{Jang2018} and tensor network schemes,
\cite{Popp2021} along with quantum-classical {\em on-the-fly} techniques,
\cite{Nelson2020} was undertaken. Together, spectroscopy and theoretical
analysis have revealed a detailed picture of the role of vibrational
modes.\cite{Ghosh2024,Song2015} High-frequency vibrational modes typically
stabilize excitonic states by trapping effects, while low-frequency modes
drive exciton transport through thermal fluctuations.\cite{Popp2021,Brey2024}
Furthermore, vibrational-electronic (vibronic) resonance effects can enter the
picture.\cite{Novoderezhkin2017}

Hence, the optimization of supramolecular assemblies for exciton transport
needs to rely on both structural and dynamical criteria, where the latter are
derived from the quantum evolution of excitonic states under the influence of
molecular vibrations and disorder. In part, the necessary theoretical
methodology has been developed over recent years, especially as far as the
effects of local vibrational modes and short-range correlated modes are
concerned. Far less understood is the role of terahertz modes and lattice
dynamics,\cite{Liu2025,Scholz2019,Klein2022} which reflect the structural
elasticity of the supramolecular assembly at a mesoscopic
level.\cite{Alexander1998,Cui2020} In highly ordered structures, these
quasi-acoustic modes are expected to play a major role in driving exciton
transport.

Against this background, some of us recently developed a new class of
scale-bridging vibronic coupling Hamiltonians, which treat collective modes on
par with local vibrational modes.\cite{Blasiak-1} This approach offers a
unified picture of exciton-vibration coupling across the full spectrum of
vibrational frequencies. Here, we combine this approach, for the first time,
with a quantum dynamical treatment using highly efficient multiconfigurational
techniques, notably the multi-layer Multi-Configuration Time-Dependent Hartree
({ML-MCTDH}) method.\cite{mctdh2000,Wang2003,Wang2015,Vendrell2011} This
quantum dynamical treatment can be combined with finite-temperature
simulations using the thermofield dynamics (TFD)
approach.\cite{Takahashi96,Barnett85}

In the computational analysis reported below, we address a three-stranded
helical PBI-based J-aggregate whose synthesis and spectroscopy are reported in
Refs.\ [\onlinecite{Herbst2017,Herbst2018,Rehhagen2020}]. A representative
section of the system is considered under periodic boundary conditions.
Besides the computation of absorption and emission spectra, we will focus on
the first-principles computation of exciton motion and the onset of the
diffusive process. Within a fully quantum dynamical treatment, details of the
subtle interplay between exciton motion, local vibrations, and collective
vibrations will be shown to emerge. In particular, we will show that
collective motions of the helical assembly couple to the exciton motion and
drive an emergent diffusive dynamics.

\section*{Methods}
\label{sec:methods}

\begin{figure}
   \centering
  \includegraphics[width=0.45\textwidth]{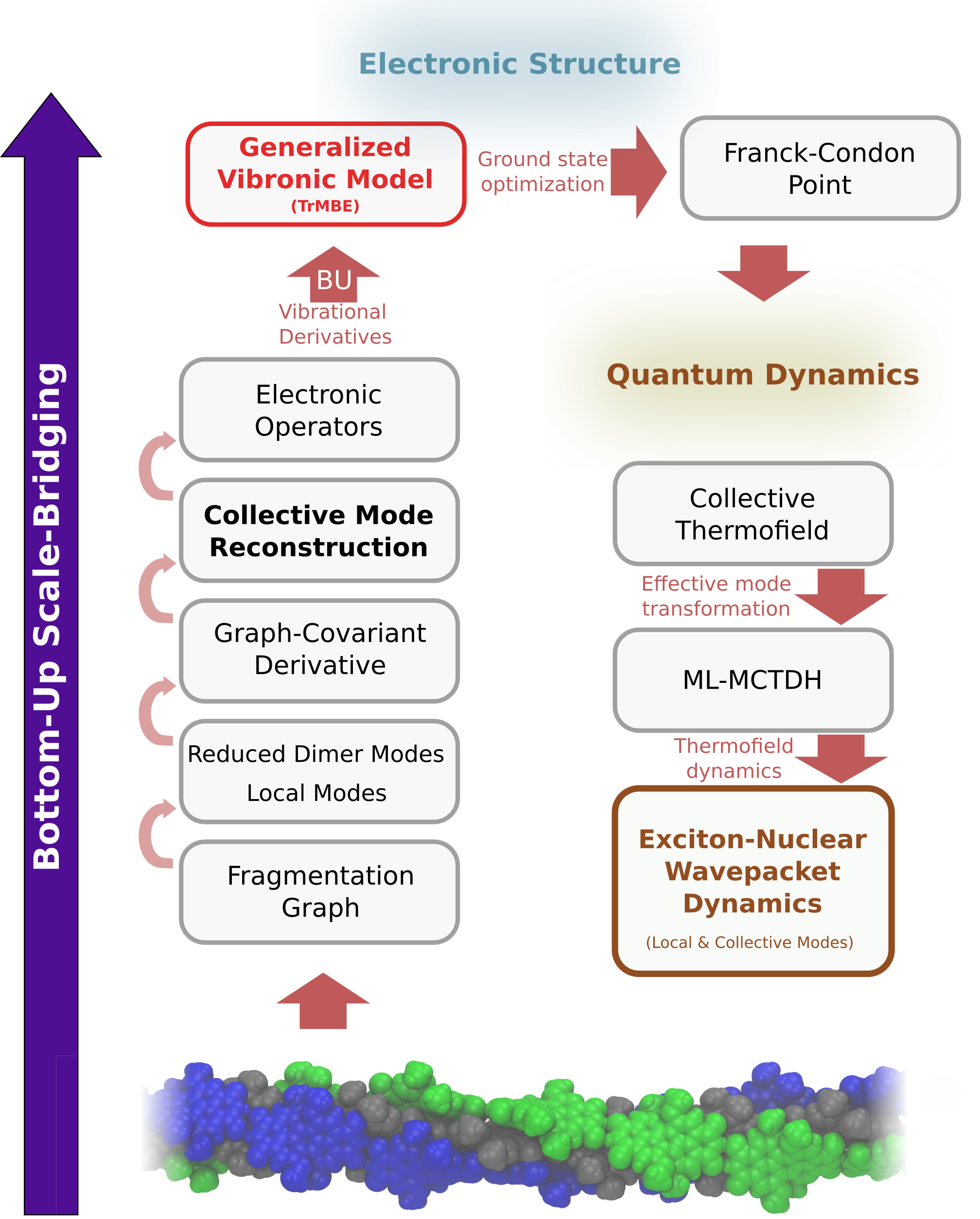}
  \caption{{Illustration of the scale-bridging approach where fragment-based
  electronic structure methods are used in a bottom-up (BU) approach (l.h.s.)
  in order to construct a generalized vibronic Hamiltonian which includes
  collective aggregate modes.\cite{Blasiak-1} Based on this, wavefunction
  dynamics {\em via} the ML-MCTDH method is conducted at finite temperature
  using the thermofield method (r.h.s.). At the bottom, the three-stranded
  helical PBI aggregate under study\cite{Herbst2017,Herbst2018} is shown.}}
   \label{fig:1}
\end{figure}

The workflow of our analysis is illustrated in Figure \ref{fig:1}. A
generalized vibronic exciton Hamiltonian is constructed for the supramolecular
aggregate, followed by quantum dynamical calculations. While a detailed
account of the construction scheme for the Hamiltonian is given in
Ref.\ [\onlinecite{Blasiak-1}], the present section addresses the aspects that
are specific to this work, in particular regarding the vibronic coupling part
of the Hamiltonian. In addition, we describe an effective mode treatment,
\cite{Popp2021,Popp-JCP-2019} along with a thermal Hamiltonian relying on the
TFD method,\cite{Barnett85,Borrelli.Gelin.SciRep.2017} and we address the
multiconfigurational quantum dynamical methods, i.e., the ML-MCTDH
approach,\cite{Wang2003} which is employed to compute absorption and emission
spectra, as well as diffusion coefficients, from real-time propagation.

\subsection*{Scale-bridging Vibronic Coupling Hamiltonian}

In the present work, exciton dynamics is described by a generalized
{\color{black} Frenkel-Holstein-Peierls} (FHP)
Hamiltonian,\cite{Popp2021,Barford22} formulated within a single-excitation
manifold of local excitations on PBI monomer fragments, and including
{\color{black} local and non-local coupling} to molecular vibrations. In the
following, we will distinguish between local vibrations, denoted ${\bf q}$,
and collective inter-fragment vibrations, denoted ${\boldsymbol{\Xi}}$.

The Hamiltonian is derived from a fragment-based transition-density many-body
expansion (TrMBE), described in detail in Ref.\ [\onlinecite{Blasiak-1}].
Excitonic properties are described in terms of one-particle reduced transition
density matrices (1-TDMs), and vibronic couplings are obtained by gradient
computations. In practice, the approach is based on electronic structure
calculations for monomer fragments and representative dimer fragments, related
to the construction used in Ref.\ [\onlinecite{Kuehn2014}]. The approach also
shares some aspects with the \textit{ab initio} Frenkel models of
Ref.\ [\onlinecite{Herbert2014-a}], regarding the fragment-diabatic state
ansatz, as well as Ref.\ [\onlinecite{MaMa2013}] regarding the electronic
structure fragmentation choice, as discussed in
Ref.\ [\onlinecite{Blasiak-1}]. The construction of the collective vibrational
manifold is related to reduced coordinate descriptions based on translations,
rotations and selected low-frequency intramolecular
motions.\cite{Houjou.JCTC_CoarseVibrations,Soprani.etal.JCTC_MMD} In the TrMBE
scheme, these modes serve as local building blocks of a graph-covariant
hierarchy that propagates structural deformations across the aggregate and
connects them directly to the coordinate-dependent electronic operators.
Therefore, the distinguishing feature of the approach is its scale-bridging
nature, that is, its capacity to describe not only local vibronic couplings,
but also collective vibronic effects, by extrapolating to long-range
deformations of a large aggregate structure. The strategy relies on the
embedding of dimer fragments into a graph representation of the full system,
along with a rigid-body superimposition of dimer structures onto reference
structures.\cite{Kabsch.ActaCrystA.1976} Graph theory representations provide
a straightforward framework for describing the connectivity and topology of
exciton transport in molecular aggregates.\cite{Jackson2015} In this fashion,
reduced vibrational modes on a dimer fragment can be rigorously related to
collective modes of the full aggregate. By freezing intra-monomer modes in
this construction, a rigid body approximation can be
made,\cite{Tobias.Arendas.Csaszar.JCTC.2022,ZepedaHerrera.etal.PCCP_Pentacene}
resulting in a separation of intramolecular vs.\ intermolecular modes. For the
present PBI aggregate, the rigid-body approximation is a good choice since
PBIs form largely planar aromatic cores; however, the procedure is not limited
to this approximation.

As mentioned above, the resulting Hamiltonian takes the form of a generalized
FHP Hamiltonian, combining Frenkel-type excitonic couplings and
vibronic effects. The Hamiltonian takes the following general form,
\begin{equation}
 \hat{\mathcal{H}} = 
 \left( \hat{\mathcal{T}}
 + \hat{\mathcal{V}}_{0} \right) {\hat{1}}_{\rm el}
 + \hat{\mathcal{V}}_{\rm el\mbox{-}vib}
\label{e:Htotal}
\end{equation}
containing the kinetic energy of the vibrations ($\hat{\mathcal{T}}$), the
zeroth-order potential part ($\hat{\mathcal{V}}_{0}$), and the
electronic-vibrational (vibronic) Hamiltonian ($\hat{\mathcal{V}}_{\rm
el\mbox{-}vib}$). Further, $\hat{1}$ is the electronic unit operator, noting
that the kinetic energy is electronically diagonal in the present diabatic
representation.

The kinetic energy takes a standard form,
\begin{equation} \label{e:t0}
 \hat{\mathcal{T}} =
 \frac{1}{2}
 \sum_I \hat{\bf p}_I^T {\bf g}_I^{-1} \hat{\bf p}_I
 +
 \frac{1}{2}
  \hat{\bf P}^T {\bf g}_{\bm{\Xi}}^{-1}
  \hat{\bf P}   \;,
\end{equation}
where the vector of momenta $\hat{\bf p}_I$ is associated with the local
normal modes $\hat{\bf q}_I$, for all monomer fragments $I$, and the vector of
momenta $\hat{\bf P}$ is associated with the collective modes
$\hat{\bm{\Xi}}$. Further, ${\bf g}_I$ and ${\bf g}_{\bm{\Xi}}$ are the metric
tensors pertaining to these two types of modes. Coriolis-type coupling terms
have been omitted in the above expression (see also
Ref.\ [\onlinecite{Blasiak-1}] for a more complete expression).

The zeroth-order potential comprises harmonic potentials of the local and
collective modes,
\begin{equation}\label{e:v0}
  \hat{\mathcal{V}}_{0} =
  \frac{1}{2} \sum_I \hat{\bf q}_I^T 
  \boldsymbol{\omega}_I^2 \hat{\bf q}_I  
  + \frac{1}{2}  \hat{\boldsymbol{\Xi}}^T
  \boldsymbol{\Omega}^2 \hat{\boldsymbol{\Xi}} 
\end{equation} 
where $\boldsymbol{\omega}_I$ and $\boldsymbol{\Omega}$ are diagonal
frequency matrices and mass-weighted normal mode coordinates are used.  

The electronic-vibrational part of the Hamiltonian contains the ground state potential and
the excited-state manifold of Frenkel configurations $\vert I_n \rangle$,
i.e., single-monomer excitations in the direct-product space spanned by the
full set of monomers,
\begin{multline}\label{e:ham_general}
  \hat{\mathcal{V}}_{\rm el\mbox{-}vib}
  =
  \hat{V}_{G} \ket{G}\bra{G}
  +
  \sum_I \sum_{n\in I} \hat{\epsilon}_{I_n}  \ket{I_n}\bra{I_n}
  \\ +
  \sum_I \sum_{nm\in I}^{n\neq m}
  \hat{\lambda}_{I_{nm}}  \ket{I_n}\bra{I_m}
  +
  \sum_{I\neq I'}
  \sum_{n\in I} \sum_{m\in I'}
  \hat{J}_{I_nI'_m}  \ket{I_n}\bra{I'_m}
\end{multline}
where $\hat{\lambda}_{I_{nm}}$ are on-site couplings between different
single-excited states ${{n,m}\in I}$, noting that we allow for different types
$n$ of single excitations on a given monomer $I$. Further, $\hat{J}_{I_nI'_m}$ are
excitonic nearest-neighbor couplings, with ${n\in I}$ and ${m\in I'}$.

In the following discussion, we also use a short-hand version of the vibronic
Hamiltonian Eq.\ (\ref{e:ham_general}),
\begin{equation}
\hat{\mathcal{V}}_{\rm el\mbox{-}vib} = \sum_P
\hat{Z}_p ( \vert P \rangle \langle P' \vert + {\rm h.c.})
\label{e:ham_short}
\end{equation} 
with the full parameter set $\{\hat{Z}_p\} \equiv \{ \hat{V}_G,
\hat{\epsilon}_{I_n}, \hat{\lambda}_{I_{nm}}, \hat{J}_{I_nI'_m} \}$, and $P =
P'$ for the electronically diagonal terms. In
Eqs.\ (\ref{e:ham_general})-(\ref{e:ham_short}), all quantities depend on the
local and collective modes $(\hat{\bf q}, \hat{\bm{\Xi}})$, including Peierls
type terms where the excitonic couplings carry a dependence on the vibrations.

As mentioned above, the Hamiltonian is derived from a fragment-based TrMBE
scheme, described in detail in Ref.\ [\onlinecite{Blasiak-1}]. At the
second-order MBE-2
level,\cite{Hankins.Moskowitz.Stillinger.JCP.1970,Ma.Ma.JPCA.2013} the
correspondence between the parameters of the FHP Hamiltonian of
Eq.\ (\ref{e:ham_general}) and the relevant MBE-2 matrix elements is specified
in Ref.\ [\citenum{Blasiak-1}].

In the present study, the dependence of the quantities $\{\hat{Z}_p\}$ on the
vibrational modes is approximated at the linear vibronic coupling (LVC)
level,\cite{koeppel_1984} by Taylor expanding the excitonic Hamiltonian around
a reference geometry ${\bf Q}_0$. The linearized expansion for
$\hat{Z}_p$ yields
\begin{equation} \label{e:ham_general_vibronic}
   \hat{Z}_p (\hat{\bf q}, \hat{\bm{\Xi}})
  = Z_p 
    + \sum_{K}\sum_{r\in K} Z_{p;Kr}^{(1)}\, \hat{q}_{Kr} 
    + \sum_j Z_{p;j}^{(1)}\, \hat{\Xi}_j
\end{equation}
where $Z_{p;Kr}^{(1)}(q_{Kr})$ and $Z_{p;j}^{(1)}(\Xi_j)$ are linear vibronic
couplings, i.e., first derivatives of the $p$th component of the electronic
Hamiltonian with respect to the local modes and collective modes. For the
ground state energy ($\hat{V}_G$), the first derivatives along with the
scale-bridging vibrational frequency analysis in local and collective mode
sub-spaces, define the approximate Franck-Condon (FC) point via $\Delta {\bf
q}_{I;{\rm FC}} = -\bm{\omega}_I^{-1} \cdot {\bf Z}_{V_G;{\bf q}_I}^{(1)}$ and
$\Delta \bm{\Xi}_{\rm FC} = -\bm{\Omega}^{-1} \cdot {\bf
Z}_{V_G;\bm{\Xi}}^{(1)}$. The explicit expressions, based on MBE-2
calculations, are further specified in Ref.\ [\onlinecite{Blasiak-1}].

At the LVC level, the vibronic couplings due to the local and collective modes
can be considered separately. They define spectral densities
(SDs),\cite{Weiss2012} which carry information on the frequency distribution
and coupling strength of the vibrational modes. From
Eq.\ (\ref{e:ham_general}), SDs pertaining to each component $p$ of the
electronic Hamiltonian are given as follows, for the local vs.\ collective
modes,
\begin{eqnarray} \label{e:SD}
J_{p,q} (\omega) & = & \frac{\pi}{2} \sum_{K}\sum_{r\in K} \frac{(Z_{p;Kr}^{(1);{\rm FC}})^2}{\omega_{q,Kr}}
\delta( \omega - \omega_{q,Kr})
\nonumber \\
J_{p,\Xi} (\omega) & = & \frac{\pi}{2} \sum_{j} \frac{(Z_{p;j}^{(1);{\rm FC}})^2}{\Omega_{j}}
\delta( \omega - \Omega_{j})
\end{eqnarray} 
In the above equations, the superscript `FC' indicates that the LVC couplings
account for the shift from ${\bf Q}_0$ to the FC point, e.g.,
$Z_{p;j}^{(1);{\rm FC}}\equiv Z_{p;j}^{(1)} + \sum_k\Omega_{jk} \Delta
\Xi_{k;{\rm FC}}$ and analogously for the local modes. From the discrete
representation of Eq.\ (\ref{e:SD}), one can extrapolate to a continuous SD
function, as the system size increases and environmental effects are included.
Besides $p$-specific SDs, cross-correlated SDs can be defined which reflect
correlated fluctuations between different electronic
components.\cite{Popp-JCP-2019}

\subsection*{Effective-mode Reduction} 

For extended molecular assemblies, the full normal-mode space, both for local
and collective modes, quickly becomes prohibitively large. In view of a
quantum dynamical treatment, it is therefore of key importance to reduce the
dimensionality of the vibrational subspace without sacrificing the accuracy of
the dynamical description. To this end, we employ an effective-mode reduction
scheme\cite{CGB2005,gindensperger_2006,HCB09a,Martinazzo11,Popp-JCP-2019}
which generates a reduced set of effective modes that couple to the electronic
subspace.

To illustrate the procedure, we use the short-hand version of the vibronic
Hamiltonian, Eq.\ (\ref{e:ham_short}), combined with the LVC expansion
Eq.\ (\ref{e:ham_general_vibronic}). The sum over vibronic coupling
contributions is now re-written as follows,
\begin{equation} \label{e:vibronic_eff}
   \hat{Z}_p (\hat{q}', \hat{\Xi}')
  = Z_p + Z_{p,q'}^{(1)}\, \hat{q}'_{p}
    + Z_{p,\Xi'}^{(1)}\, \hat{\Xi}'_{p}
\end{equation}
where effective local and collective coordinates, $\hat{q}'_{p}$ and
$\hat{\Xi}'_{p}$, have been introduced which subsume the vibronic couplings
for $\hat{Z}_p$. Proceeding analogously for all $\hat{Z}_p$ functions, a set
of effective coordinates are obtained; i.e., for $N_{\rm el}$ electronic
states, $N_{\rm el}(N_{\rm el}+1)/2$ effective coordinates result in
general.\cite{HCB09a,Popp-JCP-2019} In a next step, these primary effective
modes are orthogonalized and a full-dimensional coordinate transformation is
built, $\hat{\bf q}' = {\bf U}_q \hat{\bf q}$ and $\hat{\bm \Xi}' = {\bf
U}_\Xi \hat{\bm \Xi}$, where the primary modes are complemented by residual
modes.\cite{Popp-JCP-2019}

Overall, the dimensionality of the vibrational spaces does not change in a
first instance, but the number of effective modes, which couple to the
electronic subsystem, are generally much smaller than the number of residual
modes. At the same time, a non-diagonal form of the frequency matrices of
Eq.\ (\ref{e:v0}) arises. As a result, bilinear couplings appear which can be
cast, e.g., in a band-diagonal form, yielding a hierarchical vibronic coupling
model.\cite{Popp-JCP-2019,Popp2021} Truncation of this hierarchical model
yields a series of approximations, and correspondingly, approximated SDs can
be defined (cf.\ Eq.\ (\ref{e:SD})).\cite{HCB09a,Popp-JCP-2019} Generally,
low-order truncations give a faithful picture of the
dynamics.\cite{Popp-JCP-2019}

\subsection*{Thermofield Hamiltonian} 

Following the effective mode transformation described above, the
vibronic-coupling Hamiltonian is augmented by thermal effects, which are
especially important for the low-frequency collective modes. To this end, the
thermofield dynamics (TFD) approach\cite{Takahashi96,Barnett85} is employed,
where a thermal equilibrium state is represented in a duplicated Hilbert
space. That is, each physical mode is complemented by a fictitious twin mode.
In practice, this approach permits wavefunction calculations for thermal
states, with far less numerical effort than analogous density matrix
calculations. From the viewpoint of standard wavefunction calculations, a
number of modes have to be added, and the vibronic couplings have to be
modified.

In the following, we focus on the collective-mode subspace, which comprises
numerous modes below 100 cm$^{-1}$ which are especially susceptible to
temperature effects. We therefore refer to the part of Hamiltonian of
Eq.\ (\ref{e:Htotal}) which represents the collective modes, denoted
$\hat{\mathcal{H}}_\Xi$ in the following,
\begin{equation}
 \hat{\mathcal{H}}_\Xi = 
 \left( \hat{\mathcal{T}}_\Xi
 + \hat{\mathcal{V}}_{\Xi,0} \right) {\hat{1}}_{\rm el}
 + \hat{\mathcal{V}}_{\Xi,{\rm el\mbox{-}vib}}
\label{e:H_xi}
\end{equation}
where $\hat{\mathcal{V}}_{\rm el\mbox{-}vib}$ is computed in the LVC
approximation of Eq.\ (\ref{e:ham_general_vibronic}). As mentioned above, no direct couplings between
the local and collective-mode subspaces appear at this level. 

A thermal (th) Hamiltonian in a duplicated Hilbert space is now introduced,
\begin{equation}
 \hat{\mathcal{H}}_\Xi^{\rm th} (\hat{\bm \Xi},\hat{\bf P}; \tilde{\bm \Xi},\tilde{\bf P})
= \hat{\mathcal{H}}_\Xi(\hat{\bm \Xi},\hat{\bf P}) -
\tilde{\mathcal{H}}_\Xi(\tilde{\bm \Xi},\tilde{\bf P})
\label{e:H_th}
\end{equation}
where $\tilde{\mathcal{H}}_\Xi$ is the so-called tildian operator.\cite{Takahashi96,Barnett85} The tildian is usually defined as
$\tilde{\mathcal{H}}_\Xi = \hat{\mathcal{H}}_\Xi$ for a Hermitian Hamiltonian,
which leads to a symmetric motion in the real vs.\ tilde subspaces, where the
latter evolves backwards in time.

At the core of the TFD approach is a thermalizing transformation, i.e., a
so-called Bogoliubov transformation,\cite{Takahashi96,Barnett85} which mixes
the real and tilde subspaces. For harmonic potentials, the transformation is
given analytically and generates a so-called two-mode squeezed vacuum state,
depending on the mixing parameter $\theta = {\rm
arctanh}(\exp(-\omega/(2k_BT))$.

While the thermalizing transformation, $\hat{T}(\theta)$, acts on the
zero-temperature wavefunction to generate a thermal state, it can also be
shifted into the
Hamiltonian.\cite{Barnett85,Borrelli.Gelin.SciRep.2017,Gelin.Borrelli.AnnPhys.2017,Blasiak-3-2026}
The Hamiltonian in the ``Bogoliubov picture'' is given as
\begin{equation}
\hat{\mathcal{H}}_\Xi^{\theta} = 
\hat{T}^\dagger(\theta) \hat{\mathcal{H}}_\Xi^{\rm th} \hat{T}(\theta)
\label{e:H_theta}
\end{equation}
and acts on the zero-temperature wavefunction state.
From the vantage point of quantum dynamical calculations, 
this is a major advantage since it obviates the need to construct the
thermalized wavefunction state.

For a vibronic coupling Hamiltonian, the thermalizing transformation of
Eq.\ (\ref{e:H_theta}) leads to the following modified form, e.g., for the
component $\hat{Z}_p$ in the effective-mode representation (see
Eq.\ (\ref{e:vibronic_eff})),
\begin{equation}
\hat{Z}^\theta_p (\hat{\Xi}',\tilde{\Xi}') = \left( Z_{p,\Xi'}^{(1)}\,
\cosh(\theta_p) \hat{\Xi}'_{p} + Z_{p,\Xi}^{(1)}\,
\sinh(\theta_p) \tilde{\Xi}'_{p} \right)
\label{e:zp_thermal}
\end{equation}
In the calculations reported below, this type of thermal Hamiltonian is
employed in conjunction with the effective-mode representation
as discussed above. 

\subsection*{Quantum Dynamics at Finite Temperature}

In order to carry out quantum dynamical calculations for tens to hundreds of
electronic states and vibrational modes, highly efficient tensor network
approaches of Multi-Configuration Time-Dependent Hartree
(MCTDH)\cite{mctdh2000} type are employed, specifically a hierarchical
multi-layer (ML-MCTDH) variant.\cite{Wang2003,Vendrell2011} Finite-temperature
calculations are carried out, based on the TFD Hamiltonians discussed above.
At the LVC level, the Hamiltonian combines effective local modes, which are
not thermalized, with effective collective modes which are thermalized
according to Eqs.\ (\ref{e:H_theta})-(\ref{e:zp_thermal}).

Accordingly, the relevant hierarchical ML-MCTDH wavefunctions follow this
partitioning. Starting from a sum over first-layer configurations, 
\begin{eqnarray}
  \vert \Psi( {\bf q}, {\bm \Xi}, \tilde{\bm \Xi}, t)
  \rangle & = &
  \sum_{n}\sum_{J}
   A^{(1)}_{J,n}(t)\
  \Phi^{(1)}_{J}({\bf q}, {\bm \Xi}, \tilde{\bm \Xi}, t) 
  \vert I_n  \rangle
\nonumber \\
\label{e:psi-mlmctdh}
\end{eqnarray}
where $A^{(1)}_{J,n}$ denotes a multi-index for the first-layer coefficients,
$\vert I_n \rangle$ represent the diabatic (Frenkel-type) electronic states,
and the first-layer configurations $\Phi_{J}^{(1)}$ group together different
sets of vibrational modes. These first-layer configurations are in turn
expanded in second-layer quantities, i.e., the first-layer particle
$\Phi_{J}^{(1)}$ is expressed as a sum over products of second-layer
particles,
\begin{eqnarray}
  \Phi^{(1)}_{J}( {\bf q}, {\bm \Xi}, \tilde{\bm \Xi}, t)
  & = &
  \sum_{J_1} \sum_{J_2}
  A^{(2)}_{J_1J_2} (t)
{ \Phi^{(2)}_{J_1} ( {\bf q}, t) }
{ \Phi^{(2)}_{J_2} ({\bm \Xi}, \tilde{\bm \Xi}, t)}
\nonumber \\
\label{e:psi-1stlayer}
\end{eqnarray}
where the first second-layer particle contains the local modes while the
second particle contains the collective modes and their tilde counterparts.
The branching procedure is iteratively continued to higher layers $M$,
typically up to $M = 5$ or more. In the final layer, the intermediate
so-called single-particle functions (SPFs) are expressed in a primitive basis,
using Discrete Variable Representations (DVRs).\cite{mctdh2000}

Based on the real-time propagation, absorption and emission spectra are
computed by Fourier transformation of wavepacket correlation functions. For
the absorption spectrum, one obtains\cite{Tannor2007}
\begin{equation}\label{eq:spec_TD}
    \epsilon_{\rm abs}(\omega) = \frac{4 \pi^2 \omega \mu_{eg}^2}{3 \hbar c} 
    \int_{-\infty}^{\infty} dt\,  \langle \Psi_e(t) \vert \Psi_e(0) \rangle e^{\mathrm{i}(\omega -
    \Delta \omega_{eg}) t}
\end{equation}
where $\mu_{eg}$ is the electronic dipole moment, $\Delta \omega_{eg}$ is the
ground-excited-state gap, and the initial wavefunction, $\Psi_e(0)$, refers to
the exciton wavefunction at the ground-state equilibrium position. For the
stimulated emission spectrum, the roles of the excited state and ground state
are reversed, such that the autocorrelation function of a ground-state
wavepacket at an initial relaxed excited-state geometry is computed.

Furthermore, {\color{black} time-dependent elements of the reduced excitonic density matrix
in the Frenkel basis} are obtained as 
{\color{black} 
\begin{eqnarray}
\rho_{I,I'}(t)  &  = &
{\rm Tr} \biggl\{ \vert I \rangle \langle I' \vert
\Psi_e(t) \rangle \langle \Psi_e(t) \vert \biggr\}\,,
\label{e:site-population} 
\end{eqnarray}
} where a single electronic excitation per fragment $I$ was assumed, and the
trace is taken over the electronic and vibrational degrees of freedom.
{\color{black} The diagonal elements $\rho_{I} \equiv \rho_{I,I}$ represent
site populations, while the off-diagonal elements $\rho_{I,I'}$, $I \neq I'$,
are coherences. The latter determine the local flux,\cite{Brey2024}
\begin{eqnarray}
j_I(t) & = & \sum_{I'} 2 J_{II'}\Delta_{II'}\,  {\rm Im} \rho_{I,I'}(t)
\label{e:flux}
\end{eqnarray}
where $J_{II'}$ is the excitonic coupling of Eq.\ (\ref{e:ham_general}) and
$\Delta_{II'}$ is the lattice spacing. }

{The site populations are also used to obtain an atomistic representation of
the excitonic density, in terms of the 1-TDM generated from the TrMBE
approach, see Ref.\ [\onlinecite{Blasiak-1}]. To this end, the fragment-based
electronic 1-TDM for a Frenkel-localized state, $\rho^{\rm el}_{I} = {\rm Tr}
\{ \hat{\rho}_{\rm el} \vert I\rangle \langle G \vert \}$ (where the trace is
taken over all electronic degrees of freedom except for electron ``1''), is
weighted by the square root of the time-dependent populations of
Eq.\ (\ref{e:site-population}),
\begin{eqnarray}
     \rho_{\rm ex}({\bf r}, {\bf r}', t) & \simeq & \sum_I \rho_I^{1/2}(t)
     \rho^{\rm el}_{I} ({\bf r}, {\bf r}', t)
\label{e:exciton-density}
\end{eqnarray}
The spatially diagonal part $\rho_{\rm ex}({\bf r}, {\bf r}'={\bf r}, t)$
is displayed below to illustrate exciton motion in real space.
}
 
%

\section*{Computational Set-Up}
\label{sec:computational_setup}

\subsection*{Computational Details}
\label{sec:computational_details}

{\color{black} Computations for representative monomer and dimer fragments
within the TrMBE framework were conducted using density functional theory
(DFT)\cite{Hohenberg.Kohn.PR.1964,Kohn.Sham.PR.1965} for the ground state and
linear-response time-dependent density functional theory
(LR-TDDFT)\cite{Casida.1995,Stratmann.Scuseria.Frisch.JCP.1998} for the
excited states, with the $\omega$B97XD hybrid
functional\cite{Chai.HeadGordon.PCCP.2008} and 6-31G$^\ast$ basis
set.\cite{Hehre.Ditchfield.Pople.JCP.1972, Hariharan.Pople.TCA.1973} The
Frenkel model was validated for representative dimers. The atomistic TrMBE
calculations utilized 1176 atoms, 12726 AO basis functions, 21 electronic
states, as well as 3402 vibrational local modes reduced to 168 effective
modes. Further, 65 effective modes of collective type were obtained from a
324-dimensional redundant reduced fragment vibrational space pertaining to
dimer fragments that were used to reconstruct the collective vibrational
manifold of the full aggregate. Effective mode transformations reduced the
dimensionality of the vibrational space to 8 effective modes per PBI monomer
(168 in total) and 65 collective modes. The latter are doubled due to the use
of TFD, such that a grand total of 298 vibrational modes coupled to 21
electronic states are used in the quantum dynamical ML-MCTDH simulations.

\subsection*{Model Aggregate Structure and Fragmentation Graph}
\label{subsec:structure_preparation}

The starting structure of a three-stranded PBI aggregate (also referred to as
``PBI fiber'' in the following), was taken from
Ref.\ [\onlinecite{Herbst2018}] where wide-angle and middle-angle X-ray
scattering investigations of several types of multi-stranded PBI J-aggregates
in self-assembled liquid-crystalline phases were undertaken in a study
involving one of us. A cutout of this structure comprising 21 PBI units, i.e.,
three interlaced helical strands with seven PBI units each, was selected. This
cutout was mapped onto a fragmentation graph ${\mathcal{G}}$\cite{Blasiak-1}
shown in Fig.\ 2, reflecting the connectivities in the three-stranded helix.
Periodic boundary conditions were used with five virtual nodes per fiber end
to mimick the continuation of the fiber on both ends via applying a
screw-motion transformation to the boundary graph space.

\begin{figure*}[hbt!]
   \centering
   \includegraphics[width=0.98\textwidth]{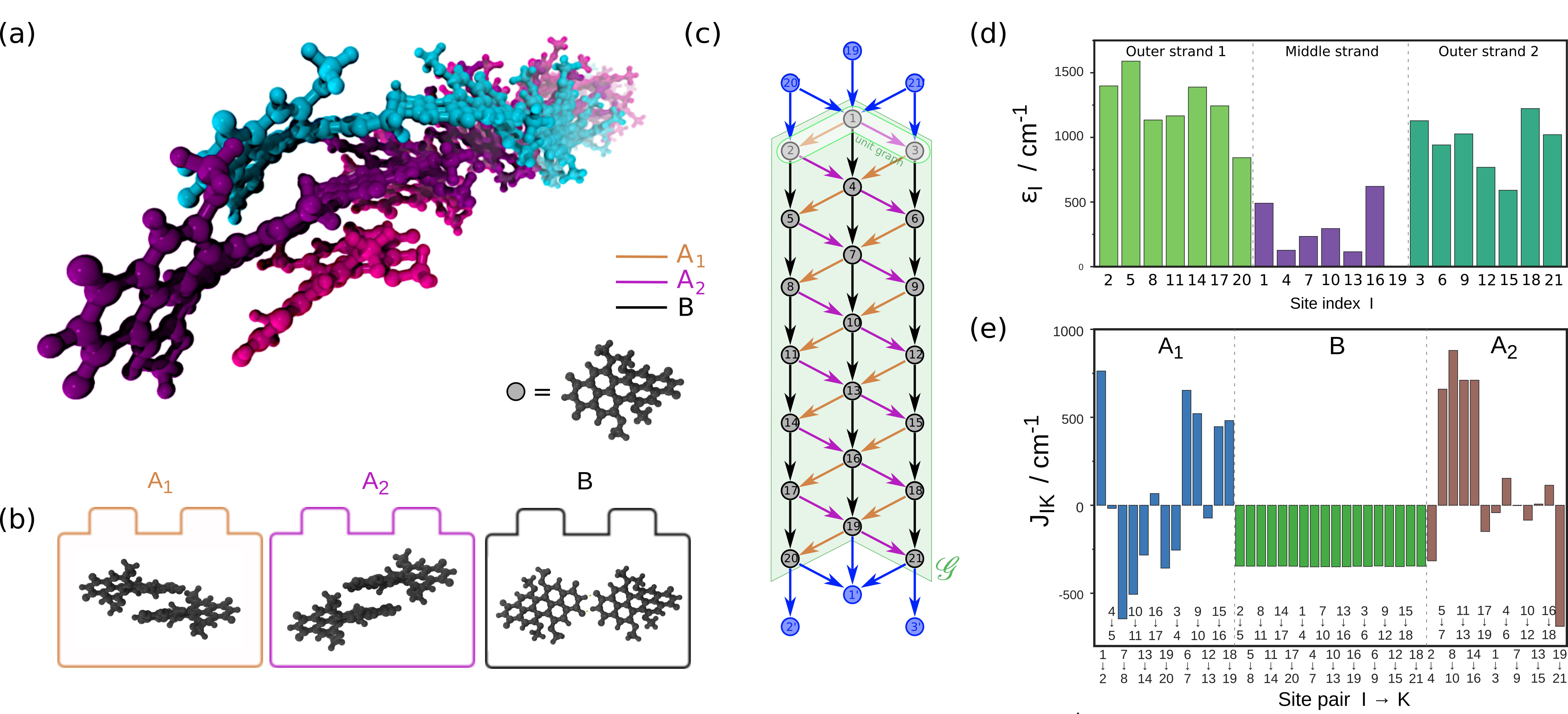}
   \caption{{a) Cutout of three-stranded PBI helical structure.\cite{Herbst2018}
    b) Representative dimers, two of which represent
    slip-stacked patterns (A$_1$, A$_2$) while the third dimer represents
    head-to-tail interaction (B). c) Fragmentation graph $\mathcal G$
    representing the connectivities in the three-stranded PBI helix. The
    relevant nearest-neighbor connectivities are color-coded according to $I
    \rightarrow\ I+ 1$ (A$_1$), $I \rightarrow\ I+ 2$ (A$_2$), and $I
    \rightarrow\ I+ 3$ (B). d) On-site energies pertaining to the three
    strands. e) Excitonic couplings pertaining to the three types of
    nearest-neighbor connectivities described by the representative dimers of
    types (A$_1$, A$_2$, B).}}
   \label{fig:2}
\end{figure*}
The fragmentation graph ${\mathcal{G}}$ is defined in terms of vertices (i.e.,
PBI monomer units) and edges (nearest-neighbor dimers). A minimal interaction
model is used where dominant nearest-neighbor contacts in the helical packing
are included: i.e., two slip-stacked interactions (A$_1$ and A$_2$) and a
head-to-tail interaction (B), see Fig.~\ref{fig:2}b-c). The graph
${\mathcal{G}}$ inherits periodicity from the regio-regular helix structure.
Figure \ref{fig:2}d) illustrates the on-site energies across the three
helices, noting that the center helix exhibits a highly favorable energetics.
In a complementary fashion, Figure \ref{fig:2}e) shows the excitonic couplings
pertaining to the connectivities of type (A$_1$, A$_2$, B). While significant
fluctuations, including sign changes, occur in the sets of slip-stacked
couplings (A$_1$, A$_2$), the head-to-tail interactions (B) are almost
constant.

Since the number of geometrically distinct dimer fragments grows rapidly with
the size of the aggregate, the computation of vibronic couplings for the
intermolecular modes associated with the graph edges can be prohibitive. As
detailed in Ref.\ [\onlinecite{Blasiak-1}], we therefore introduce
representative dimers (RDs) which serve as proxy representatives for each edge
type. Reduced intermolecular modes are computed for these RDs, while assuming
the constituent monomers as rigid (rigid-body
approximation).\cite{Tobias.Arendas.Csaszar.JCTC.2022,ZepedaHerrera.etal.PCCP_Pentacene}
As detailed in Ref.\ [\onlinecite{Blasiak-1}], a key step in the procedure is
the mapping of the reduced dimer modes onto the collective modes of the full
aggregate. As a result, all collective aggregate modes are derived from
information on the reduced vibrational space of the RDs.

In line with the above discussion, three RDs of (A$_1$, A$_2$, B) type were
identified (see Fig.~\ref{fig:2}b) and characterized at the
$\omega$B97XD/6-31G(d) level of theory. These RDs capture the abovementioned
dominant pair-wise slip-stacking and head-to-tail interactions.

\subsection*{Reference Geometry}
\label{subsec:ref_geometry}

Based on the cutout of the reference structure as described above, equipped
with periodic boundaries, several adjustments were made. First, in view of
reducing the computational cost, bulky side-chains were discarded since these
do not contribute to the $S_0\ \rightarrow\ S_1$ monomer transition relevant
for the excitonic states. The core PBIs were capped with CH$_3$ groups. Next,
constrained geometry optimizations of the reference monomer (RM) were made,
such that local strains involving bond lengths or methyl group rotations were
relaxed while leaving the global aggregate geometry unchanged. Partial
geometry optimization was carried out using the conjugate gradient method with
a rough energy threshold of $0.1$~a.u. The resulting pre-optimized PBI
aggregate shown in Fig.\ \ref{fig:2} defines the reference geometry ${\bf
Q}_0$ for the model.

We further note that the present implementation does not account for geometric
frustrations, i.e., the fragmentation graph defines an ideal system where
deformations are not path-dependent; see Ref.\ [\onlinecite{Blasiak-1}] for
details. For this reason, geometry optimizations which do not comply with
these model assumptions are avoided. 

\subsection*{Diabatization of Building Blocks}
\label{subsec:vibrational_analysis_diabatization}

Once the local and collective vibrational modes were calculated, LR-TDDFT
calculations were performed on the RM ($S_1$ state) and RDs ($S_1$ and $S_2$
states), that were used as references for diabatization by projection onto
locally excited
states.\cite{Cimiraglia.etal.JPB.1985,Neugebauer.JCP.2004,YaghoubiJouybari.etal.JCTC.2020}
Diabatization tests for RDs with dimer centered basis sets
(DCBS)\cite{Chalasinski.Gutowski.ChemRev.1988} revealed that despite the small
AO basis set (6-31G*) the effect of basis set superposition error
(BSSE)\cite{Boys.Bernardi.MolPhys.1970} on the diabatic Hamiltonians is
negligible. Thus, monomer centered basis sets
(MCBS)\cite{Chalasinski.Gutowski.ChemRev.1988} were used throughout to
minimize the computational cost. First derivatives with respect to reduced
modes and local modes were computed numerically using central stencil finite
differences with differentiation steps in the monomers and dimers of 0.010 and
0.030 \AA, respectively. The numerical stability of the resulting derivatives
has been confirmed. A total number of 2874 electronic structure single points
were generated and executed by using the \texttt{Gaussian} 16
program.\cite{g16} The 1-TDMs were parsed and converted to the \texttt{Psi4}
AO basis \cite{Smith.etal.JCP_Psi4} convention, and diabatic Hamiltonians and
transition dipole moments were computed for each finite difference displaced
structure using the \texttt{EOPDev} software\cite{EOPDev} which is a plugin
library to the \texttt{Psi4} program.\cite{Smith.etal.JCP_Psi4}

%
%
\subsection*{Quantum Dynamics Setup}
\label{subsec:quantum_dynamics_setup}

{As mentioned above, the connectivities of the graph from Fig.\ \ref{fig:2} in
conjunction with the effective mode procedure generate a vibrational space
comprising 168 local modes and 65 collective modes, where the latter are
duplicated in the TFD procedure. As a result, ML-MCTDH calculations are
conducted for 298 modes coupled to 21 electronic states.}

ML-MCTDH simulations were carried out using the Heidelberg
package,\cite{MCTDH-HD} with a hierarchical wavefunction structure organized
into seven layers. Based on the standard single-set wavefunction structure,
all electronic states are combined into one particle, which is strongly
correlated with the vibrational branches of the multi-layer tree. The
vibrational subspace was separated into local and collective mode branches,
which in turn undergo multiple bifurcations. The collective modes were
assembled in symmetric layers that couple the real and tilde collective modes
in the last layer. The primitive basis was defined in terms of a harmonic
oscillator discrete variable representation (DVR) for all modes, comprising
between 40 and 64 basis functions. The number of single-particle functions
ranges from 4 to 7, permitting convergence of the simulations up to 7\% in
terms of natural orbital populations (maximum-over-time natural weight).
The TrMBE Hamiltonian at the linear vibronic coupling
(LVC) level contained in total 6537 parameters (at 0 K) that were retained
from the full precision Hamiltonian after applying a threshold of 1~cm$^{-1}$.
The ML-MCTDH simulations evolved 25180 configurations up to 1~ps, where the
first 200 fs were used for the analysis to ascertain that the periodic
boundaries did not affect the dynamics.

Assessment of the overall numerical effort shows that the LVC parametrization
and the quantum dynamical simulations are the most demanding parts of the
workflow.

\section*{Results and Discussion}

\subsection*{Steady-State Spectroscopy}

\begin{figure}
   \centering
   \includegraphics[width=0.4\textwidth]{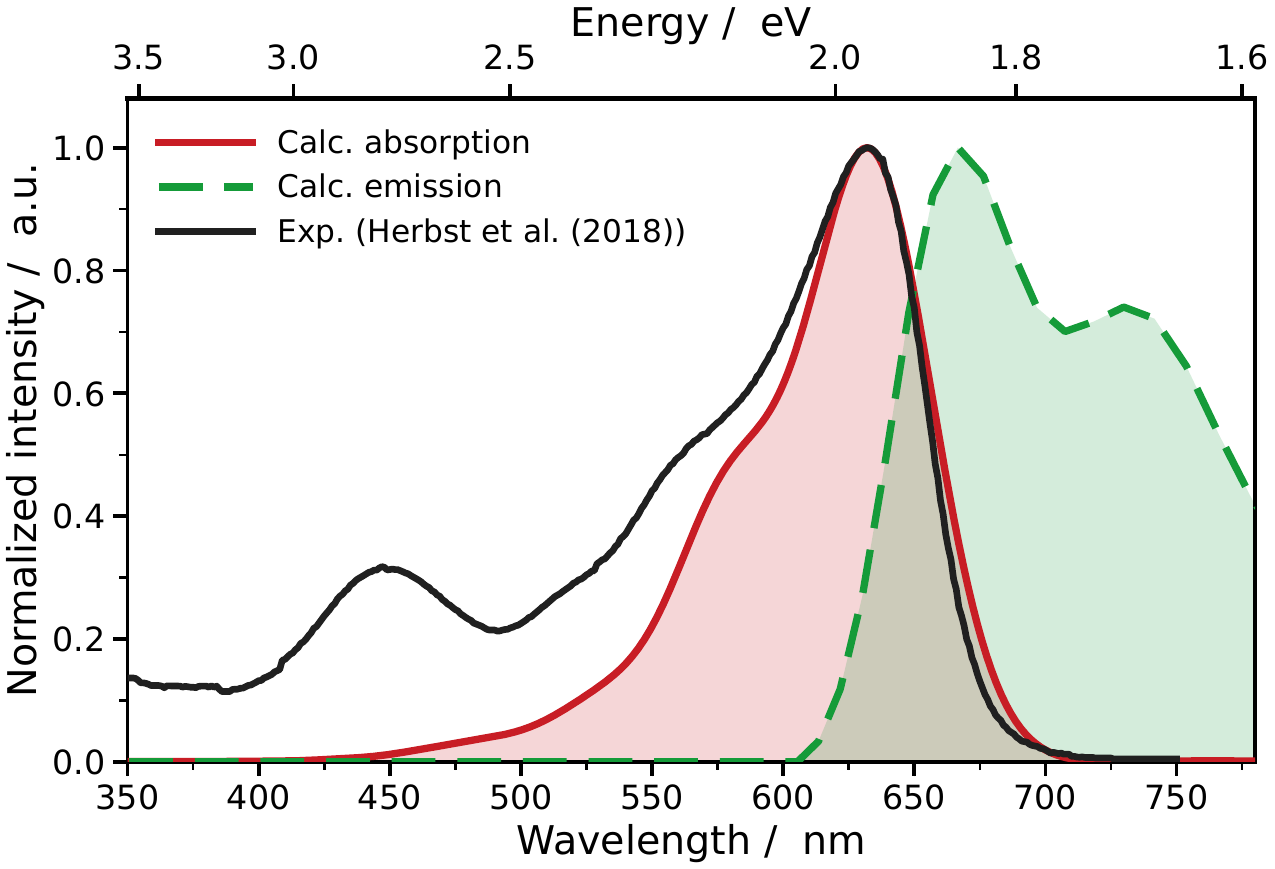}
   \caption{Computed UV-vis absorption and stimulated emission spectra for the
   three-stranded PBI aggregate.
   The experimental absorption spectrum\cite{Herbst2018} is shown for
   comparison.}
    \label{fig:3}
\end{figure}

Based on the time-dependent expression Eq.\ (\ref{eq:spec_TD}) for the
vibrationally resolved absorption spectrum and an analogous expression for the
emission spectrum, these spectra are obtained as illustrated in Figure
\ref{fig:3}. Comparison with the experimental absorption
spectrum\cite{Herbst2018} as illustrated in the figure, shows good agreement
of the spectral envelope of the dominant electronic transition around 625 nm,
including the shoulder ($\sim$560 nm) which corresponds to a high-frequency
progression. {\color{black} The experimental red shift due to J-aggregation
(0.27 eV)\cite{Herbst2018} is well reproduced by the calculations (0.29 eV).}

In Figure \ref{fig:3}, a second band around 450 nm is not reproduced by our
calculations since this would necessitate accounting for a second excited
state on the PBI fragments. While this is feasible within our approach (see
Eq.\ (4)) the present study is restricted to a single excited state per
fragment. The computed emission spectrum is red-shifted and shows a
mirror-symmetric vibronic fine structure with a slight shift in intensities.

\subsection*{Diffusive Exciton Motion}
\label{sec:diffusion_coefficient}

Snapshots of the diffusive real-time dynamics obtained from ML-MCTDH
computations at $T = 300$ K are shown in Figure \ref{fig:4}, at $t=0$ fs,
$t=3$ fs, $t=10$ fs, $t=30$ fs, and $t=200$ fs. Atomistic densities,
reconstructed from the TrMBE procedure according to
Eq.\ (\ref{e:exciton-density}), are shown next to a schematic representation
which illustrates the time-dependent occupation $\{ \rho_I(t) \}$ of the PBI
fragments. Starting from a localized initial condition on the central strand,
an initial expansion of the excitonic density orthogonal to the PBI fiber axis
is seen to take place during the first $\sim$20 fs. This is followed by a
contraction of the exciton, {\color{black} indicating exciton trapping,
induced by the high-frequency local modes. Analysis of the adiabatic states
shows that the lowest, nodeless Frenkel state remains predominantly populated.
Subsequent motion shows the onset of diffusion, mainly directed along the
fiber axis, see the discussion below.} This picture is in line with
observations in Ref.\ [\onlinecite{Rehhagen2020}], where a largely
one-dimensional transport in double and quadruple PBI helices was inferred
from experimental data.

\begin{figure*}[bt!]
   \centering
  \includegraphics[width=0.88\textwidth,angle=0]{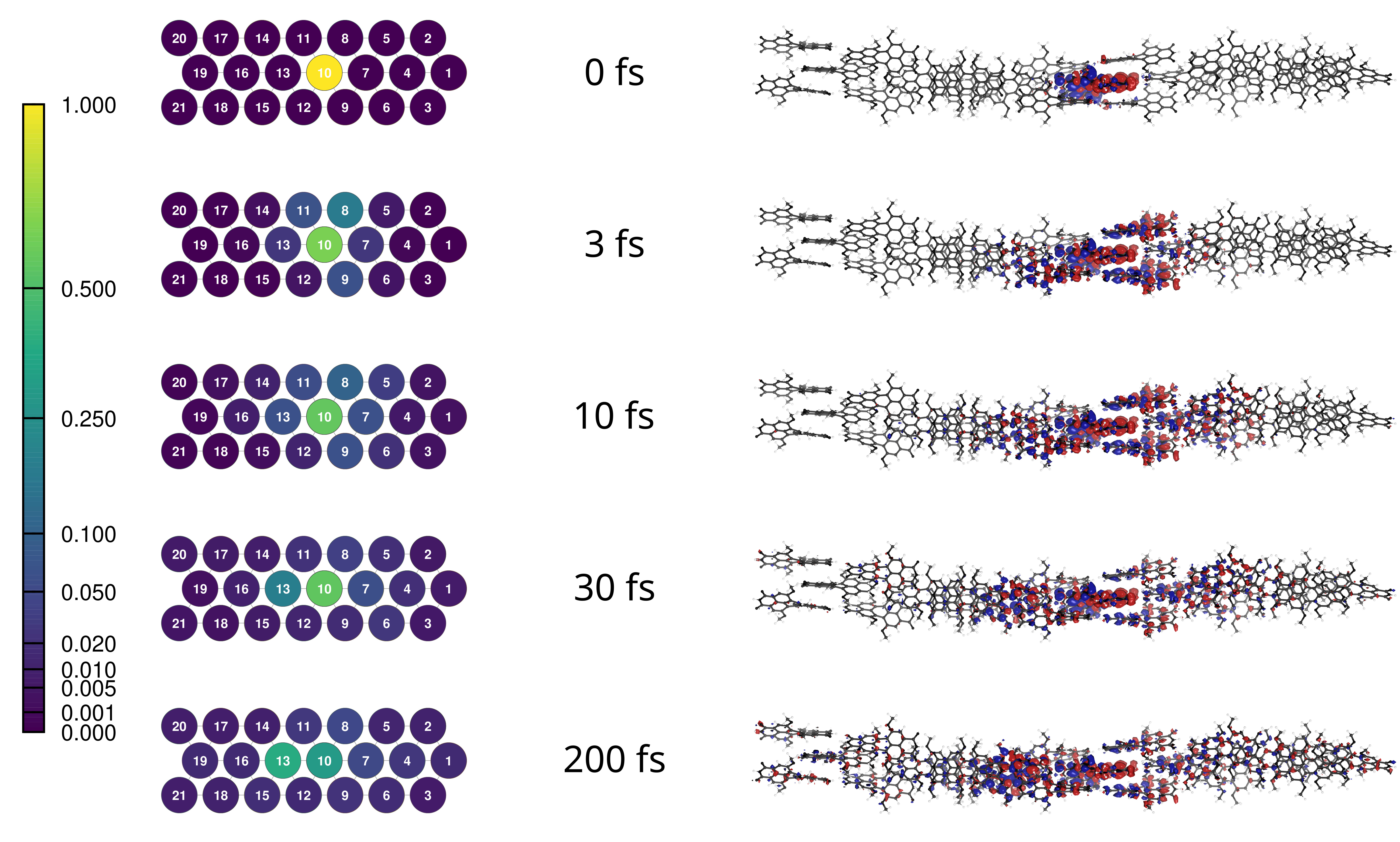}
  \caption{Snapshots of real-time exciton dynamics at $T =$ 300K. L.h.s.:
  Schematic representation in terms of the fragmentation graph of Fig.\ 2,
  where fragment occupancies $\{ \rho_I (t) \}$
  are shown according to the density scale. R.h.s.:
  Complementary real space atomistic representation in terms of reconstructed
  excitonic densities according to Eq.\ (\ref{e:exciton-density}). An initial expansion of the exciton density
  perpendicular to the fiber axis is seen to be followed by the onset of
  diffusive exciton transport along the fiber axis.}
  \label{fig:4}

  \vspace*{0.5cm}

%
%
   \includegraphics[width=0.98\textwidth]{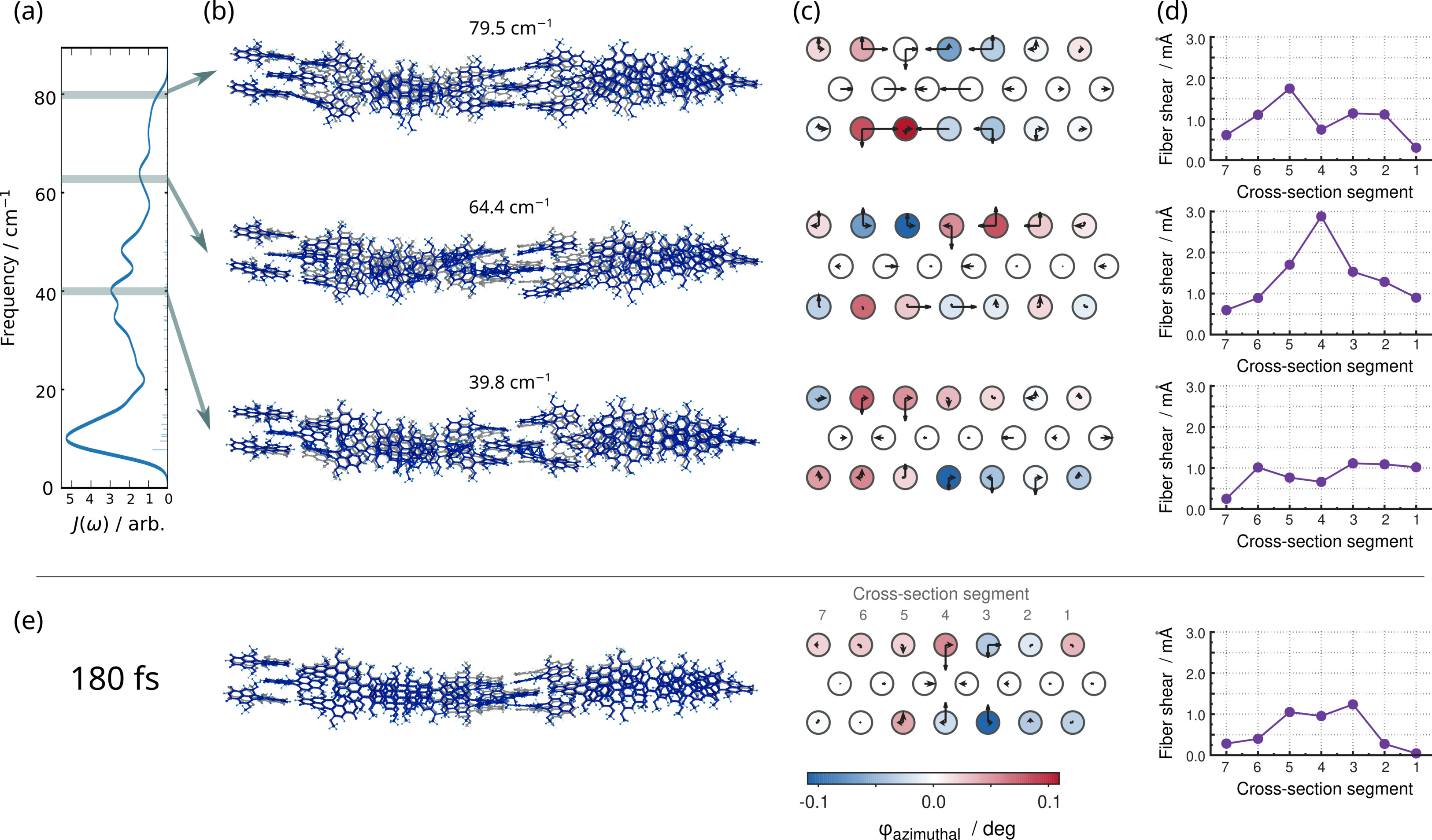}
   \caption{a) Collective mode spectral density, averaged over electronically
   diagonal
   contributions. b) Representation of selected collective modes, with
   frequencies indicated by vertical bars in the spectral density
   (displacements are scaled up by a factor of 60). c) Schematic representation
   in terms of the fragmentation graph, with arrows indicating Cartesian
   displacements of the center-of-mass of the individual fragments and color
   coding indicating azimuthal displacements. d) Mode-specific shear type
   deformation of the PBI fiber along the segments. e) Net conformational
   change of the PBI fiber at 180 fs, with a corresponding representation in
   terms of the fragmentation graph and the net shear deformation of the PBI
   fiber along the segments.}
   \label{fig:5}
\end{figure*}

Concomitantly with the exciton motion, the geometry of the PBI fiber changes
{\color{black} slightly}, suggesting a role of conformational modes. In order
to unravel this geometric change in terms of individual mode contributions,
spectral densities for the local vs.\ collective modes are constructed, based
on Eq.\ (\ref{e:SD}). While the local mode SDs are strongly peaked around 1600
cm$^{-1}$, corresponding to high-frequency stretching modes, the
collective-mode SDs cover a range between 7 and 80 ~cm$^{-1}$. The nature of
these latter vibrations spans fiber bending, torsions, shear and helix
breathing.

{\color{black} The high-frequency modes clearly {\color{black} dominate} the
initial exciton dynamics up to $\sim$50 fs and give rise to trapping effects
and vibronic excess energy. This is in line with their large contribution to
the reorganization energy, i.e., 0.26 eV in contrast to 0.015 eV due to the
collective modes, as obtained by geometry optimization based on the LVC model.
Conversely, the collective modes feed thermal energy into the excitonic
subsystem and give rise to a {\color{black} slight structural} change
accompanying the onset of diffusive dynamics.} This {\color{black} structural}
change is a result of many individual collective-mode contributions,
determined by the spectral density (Figure \ref{fig:5}a). Several contributing
collective modes and the associated displacements are illustrated in Figure
\ref{fig:5}b)-c). All these contributions add up to a net contraction
{\color{black} (of the order of 1 m\AA)} and twist effects {\color{black} (of
the order of 0.1$^\circ$)} around the location of the exciton, shown in Figure
\ref{fig:5}d).

As a result, exciton motion and vibronic displacements of both high-frequency
and low-frequency collective modes are a highly correlated response to
photoexcitation. The local contraction and twist of the PBI fiber at the
location of the initial exciton is determined by the concerted action of many
collective modes that trigger exciton diffusion.

\subsection*{Diffusion Coefficients}

Based upon the time-dependent site populations obtained from 
real-time ML-MCTDH dynamics according to Eq.\ (\ref{e:site-population}), 
an approximate model for exciton diffusion is defined as follows.

We distinguish diffusion along the PBI fiber axis from diffusion perpendicular to
the fiber axis. Denoting the center of the $I$th fragment as ${\bf r}_I$, the
position of the exciton projected along the fiber axis is given as
\begin{equation}
{r}_{I,\parallel} = ({\bf r}_I - {\bf r}_0) \cdot {\bf e}_{\parallel}
\end{equation}
where ${\bf r}_0$ is the geometric center of the fiber,
${\bf r}_0 = \frac{1}{N} \sum_I^N {\bf r}_I$,
and ${\bf e}_{\parallel}$
is the unit vector defining the fiber axis.
Then, the time-dependent variance of the exciton distribution along the fiber axis is given as 
\begin{equation}
\sigma^2_\parallel(t) = \sum_I \rho_I(t) \left( {r}_{I,\parallel} - \langle
{r}_{I,\parallel}\rangle (t)\right)^2
\end{equation}
{\color{black} with the time-dependent site populations
$\rho_I(t)$ 
of Eq.\ (\ref{e:site-population}) and the mean value 
$\langle {r}_{I,\parallel} \rangle (t) = \sum_I
\rho_I(t) {r}_{I,\parallel}$.} 
Likewise, the variance of the exciton distribution perpendicular to the fiber axis
can be defined as 
\begin{equation}
\sigma^2_{\bot}(t) = \sum_I \rho_I(t) \left( {\bf r}_{I,\bot} - \langle{\bf r}_{I,\bot}\rangle(t)\right)^2
\end{equation}
where
${\bf r}_{I,\bot}$ is the component of ${\bf r}_{I}$ perpendicular to the
fiber axis, defined as
${\bf r}_{I,\bot} = {\bf e}_{\parallel} \times ( ({\bf r}_I - {\bf r}_0) \times
{\bf e}_{\parallel})$, and the time-evolving mean value is 
$\langle {\bf r}_{I,\bot}(t) \rangle = \sum_I \rho_I(t) {\bf r}_{I,\bot}$.

\begin{figure}
   \centering
   \includegraphics[width=0.5\textwidth]{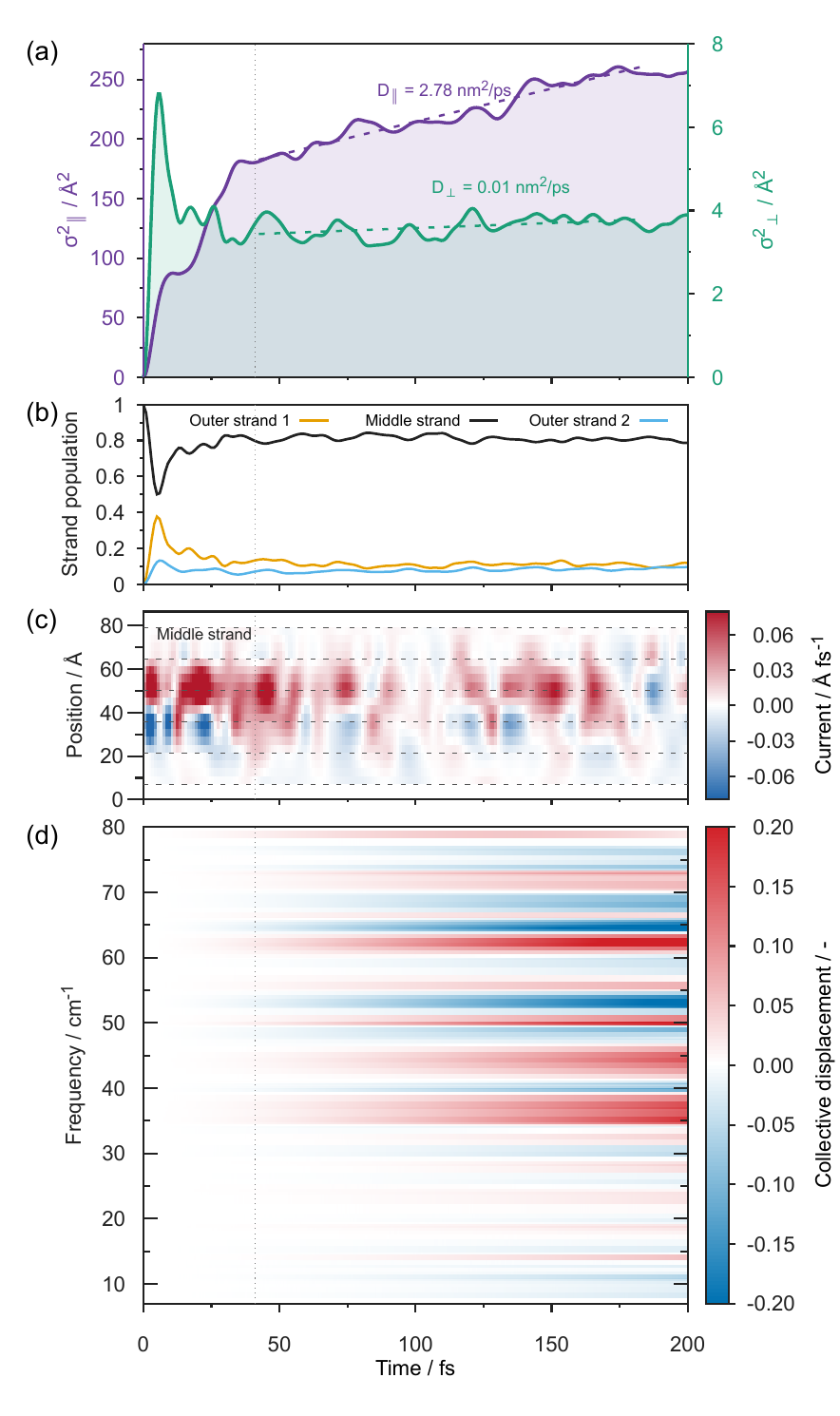}
   \caption{{a) Time-dependent variances (MSDs) parallel (violet) and
   perpendicular (green) to the PBI fiber axis, on a time scale of 200 fs.
   From a linearized approximation (dashed lines), diffusion coefficients are
   computed. {\color{black} b) The excitonic population on the middle
   vs.\ outer strands is shown. c) The flux $j_{\parallel,I}$ is shown for the
   sites along the middle strand. Dashed lines indicate the position of the
   PBI monomers along the middle strand.} d) On the same time scale,
   vibrational mode displacements are shown for the collective modes.}}
    \label{fig:6}
\end{figure}

The variances $\sigma^2_{\parallel}$ and $\sigma^2_{\bot}$ play the role of
mean squared displacements (MSDs) for the exciton motion parallel and
perpendicular to the fiber axis. The time evolution of these variances is
shown in Figure \ref{fig:6}a), highlighting an initial ultrafast regime where
the excitonic density expands perpendicular to the fiber axis, followed by
{\color{black} an intermediate-time} regime where motion is predominantly
observed along the fiber axis. {\color{black} Figure \ref{fig:6}b) shows that
the initial transients involve significant redistribution of excitonic density
between the strands, followed by predominant occupancy of the middle strand.
Strikingly, a coherent flux is observed along this strand, as seen in Figure
\ref{fig:6}c). That is, the middle strand functions as an exciton transporting
wire.} Many collective modes contribute to the dynamics, as can be inferred
from the displacements shown in Figure \ref{fig:6}d).

{\color{black} Further analysis shows that the initial regime is reproduced by
a dynamics in the absence of collective modes, suggesting that this sub-50 fs
response is induced by the local high-frequency PBI modes. Conversely, the
evolution from ca.\ 50 fs onwards is largely determined by the collective
low-frequency modes. Transport along the middle strand can acquire coherent
character since static disorder is minimal as compared with the outer strands
(see Figure \ref{fig:2}d)-e)). At the same time, dynamical disorder due to
fluctuations of both site energies and excitonic couplings is limited for the
collective modes and larger, but highly correlated, for the high-frequency
modes. In addition, significant fluctuations affecting
the transfer between the middle and outer strands, mainly induced by the
collective modes, enhance the concentration of excitonic density at the center
of the helix.}
 
Using the Einstein relation, the diffusion coefficients parallel and
perpendicular to the fiber axis can be estimated as follows in a normal
diffusion regime,
\begin{equation}
 \sigma_\parallel^2(t) = 2 D_\parallel t \qquad ,
 \qquad \sigma_\bot^2(t) = 2 D_\bot t
\end{equation}
In practice, the shortest-time transients are disregarded and the
approximately linear part of $\sigma^2(t)$ was selected, such that the slope
was obtained from the chosen time window. The resulting diffusion coefficients
$D_\parallel$ and $D_\bot$ should be interpreted as effective one-dimensional
diffusion coefficients along the directions parallel and perpendicular to the
fiber axis. Since the periodic boundary conditions affect the spreading of the
excitonic density, a PBI fiber of suitably extended length has to be simulated.

\begin{table}[htb!]
\vspace*{0.5cm}
  \centering
  \setlength{\tabcolsep}{20pt}
\caption{Diffusion coefficients in units of [nm$^2$/ps]. First column: Temperature.
Second column: Approximate 1D diffusion coefficient along the center helix.
Third and fourth columns: parallel and perpendicular components, including all
three helices. In the first row, reference results at $T = 0$K in the absence of
the collective modes are indicated.}
\label{tab:gtensor}
\begin{tabular}{cccc}
\toprule\toprule {$T$}[K] & $D$ & $D_\parallel$ & $D_\perp$
\\ \midrule
0$^{(\ast)}$ & 1.5$^{(\ast)}$ & 0.4$^{(\ast)}$ & $\sim$0$^{(\ast)}$ \\
\midrule
4   & 2.0 & 1.7 & --    \\
60  & 1.3 & 0.8 & $\sim$0 \\
100 & 1.7 & 1.4 & $\sim$0 \\
200 & 2.2 & 2.7 & 0.007 \\
300 & 2.4 & 2.8 & 0.012 \\
\bottomrule \bottomrule
\end{tabular}
{\small $^{(\ast)}$Reference values at $T = 0$K, in the absence of collective modes.}
\vspace*{0.5cm}
\end{table}

Table 1 reports the resulting diffusion coefficients at several temperatures
between 0 K and 300 K. Results for an approximate 1D estimate along the PBI fiber
axis are also included (second column). For reference, the first row shows diffusion
coefficients in the absence of the collective modes, i.e, due solely to the
local modes at zero temperature.

Two key features can be deduced from Table 1. First, diffusion is most
efficient parallel to the fiber axis  ($D_\parallel$), as already suggested above and in line
with the observations of Ref.\ [\onlinecite{Rehhagen2020}]. This can be
rationalized in terms of the site energies and excitonic couplings, which are
especially favorable for transport along the central strand, as illustrated in
Figure \ref{fig:2}. Hence, the central strand effectively acts as a protected 1D
channel, whose energetics is further stabilized by exciton trapping effects.

Second, the temperature dependence exhibits a turnover, with faster diffusion
at the lowest temperature ($D_\parallel$ = 1.7 nm$^2$/ps at 4 K) than at
higher temperature ($D_\parallel$ = 0.8 nm$^2$/ps at 60 K) while the
$D_\parallel$ values increase from 60 K onwards up to 2.8 nm$^2$/ps at 300 K.
This can be interpreted in terms of an initial slowing down of diffusion due
to disorder, followed by an increase once thermal fluctuations overcome the
local energy gaps created by the site energies. These temperature regimes are
related to earlier observations for PBI aggregates with a significant degree
of disorder.\cite{Kaiser2009} Clearly the effect of thermalized collective
low-frequency modes causes efficient diffusion. As underscored by Figure
\ref{fig:6}, a large number of collective modes drive the diffusion process at
finite temperature.
 
The values of the diffusion coefficients, up to 2.4 nm$^2$/ps at 300 K, are
intermediate between the values obtained experimentally for double-stranded
and quadruple-stranded PBI helices in Ref.\ [\onlinecite{Rehhagen2020}].
{\color{black} The corresponding exciton diffusion length, $L_{D,\parallel} =
(D_\parallel \tau)^{1/2}$ for one-dimensional motion, with an excitonic
lifetime $\tau \sim$ 2 ns,\cite{Rehhagen2020} is around $L_{D,\parallel}
\sim$ 75 nm. This value reflects the highly ordered nature of the active
transport channel, despite the significant degree of disorder in the material,
see also the discussion in Ref.\ [\onlinecite{Lin2010}]. In comparison, values $L_{D}
\sim$ 20 nm appear for typical amorphous materials employed in
optoelectronics.}

\section*{Conclusions}
\label{sec:conclusions}

In this study we have demonstrated the essential role of collective,
quasi-acoustic vibrations in driving exciton motion in highly ordered PBI
supramolecular assemblies. The role of supramolecular lattice deformations has
been pointed out previously in the study of nanotubular
J-aggregates\cite{Klein2022} and the electro-mechanical response in organic
crystals.\cite{Landi2021} Furthermore, similar effects have been studied
in the context of deformation potential theory\cite{Levikovich1974,Wu2021} which
describes strain effects on the band structure in semiconductors and solids.
These effects have recently been addressed from a time-dependent
perspective.\cite{Heller2024}

In order to capture the dynamical effects of collective modes, a novel,
scale-bridging vibronic coupling Hamiltonian\cite{Blasiak-1} was combined with
high-dimensional wavefunction dynamics at finite temperature. This
first-principles approach relies solely on the experimental structure as
input, and yields a fully quantum description of exciton diffusion. The
atomistic details of exciton motion can be resolved based upon the underlying
many-body expansion\cite{Hankins.Moskowitz.Stillinger.JCP.1970,Ma.Ma.JPCA.2013} electronic
structure treatment. Importantly, the coupling between exciton motion and
vibrational motions is treated accurately, at the level of nonadiabatic,
multiconfigurational wavefunction dynamics.\cite{Wang2015,Popp2021} These
methods are able to treat tens to hundreds of electronic states and
vibrational modes, as illustrated in the present study.

Even though this approach is used at the level of the well-established linear
vibronic coupling (LVC) approximation in the present work, its uniqueness lies
in the scale-bridging quality, in that long-range correlated, collective modes
are treated from first principles, on par with local vibrations. Therefore,
this type of approach is naturally a development towards the connection
between molecular LVC models and deformation potential
theory.\cite{Levikovich1974,Heller2024}
 
Our computed diffusion coefficients, of the order of 2.8 nm$^2$/ps at 300 K,
are in good agreement with experimental results for related multi-stranded PBI
assemblies.\cite{Rehhagen2020} Following initial transients, diffusive
dynamics in a normal regime was observed, essentially along the central PBI
strand which acts as a conductive channel due to favorable energetics. The
observation of effectively one-dimensional diffusion is in agreement with a
previous interpretation of experimental results.\cite{Rehhagen2020}
Strikingly, exciton motion is accompanied by a collective contraction and
twisting motion of the three-stranded helix. Detailed analysis reveals that a large
number of collective low-frequency modes participate in the dynamics and guide
exciton motion. The temperature dependence of the emergent diffusive process underscores the role
of the collective modes. Interestingly, a turnover profile is observed, with a
minimum around $T \sim$60 K, and a near-linear increase towards higher
temperatures.

Beyond the system addressed in this work, the present method should prove
highly useful in the molecular engineering of supramolecular materials for
optoelectronics and organic photovoltaics. {\color{black} This connects to
strain engineering, which has recently proved a promising strategy to control
exciton transport in 2D materials.\cite{Lee2023}} With abundant experimental
information available, the present method responds to the necessity of
characterizing not only the details of the energetics, but also vibronic
effects, which can have a major effect on the transport dynamics in
{\color{black} molecular materials}.

\section*{Acknowledgments}

We gratefully acknowledge funding by Goethe University Frankfurt and
by the German Research Foundation (DFG grant BU-1032/6-1). 
We thank Ryan Himmler and Jan Wunderlich for their contributions to 
the development and application of the workflow described in this paper.

\end{document}